\documentclass[pdflatex,sn-nature,iicol]{sn-jnl}

\usepackage{pdfpages}
\usepackage{graphicx}%
\usepackage{multirow}%
\usepackage{amsmath,amssymb,amsfonts}%
\usepackage{amsthm}%
\usepackage{mhchem}
\usepackage{mathrsfs}%
\usepackage[title]{appendix}%
\usepackage{xcolor}%
\usepackage{textcomp}%
\usepackage{manyfoot}%
\usepackage{booktabs}%
\usepackage{algorithm}%
\usepackage{algorithmicx}%
\usepackage{algpseudocode}%
\usepackage{listings}%

\theoremstyle{thmstyleone}%
\theoremstyle{thmstyletwo}%

\theoremstyle{thmstylethree}%

\begin{document}
\title[Article Title]{The first precursor shapes the buried interfaces in ultrathin hafnium zirconate}


\author*[1,4]{\fnm{Erik} \sur{Wikare}}\email{erik.wikare@eit.lth.se}

\author[1,4,5]{\fnm{Judith} \sur{Knabe}}\email{judith.knabe@eit.lth.se}

\author[2,4]{\fnm{Rosemary} \sur{Jones}}\email{rosemary.jones@maxiv.lu.se}

\author[1,4]{\fnm{André} \sur{Andersen}}\email{andre.andersen@eit.lth.se}

\author[2]{\fnm{Alexander} \sur{Klyushin}}\email{alexander.klyushin@maxiv.lu.se}

\author[3,4]{\fnm{Nishant} \sur{Patel}}\email{nishant.patel@fysik.lu.se}

\author[3,4]{\fnm{Hariprasad Parayil} \sur{Kalappurackal}}\email{hariprasad.parayil\_kalappurackal@fysik.lu.se}

\author[1,4]{\fnm{Robin} \sur{Athle}}\email{robin@alixlabs.com}

\author[2,3,4]{\fnm{Joachim} \sur{Schnadt}}\email{joachim.schnadt@fysik.lu.se}

\author[3,4,6]{\fnm{Rainer} \sur{Timm}}\email{rainer.timm@fysik.lu.se}

\author[1,4,5,6]{\fnm{Mattias} \sur{Borg}}\email{mattias.borg@eit.lth.se}

\affil*[1]{\orgdiv{Division of Electromagnetics and Nanoelectronics, Department of Electrical and Information Technology}, \orgname{Lund University}, \city{Box 118}, \orgaddress{\postcode{221 00} \city{Lund},  \country{Sweden}}}

\affil[2]{\orgdiv{MAX IV Laboratory}, \orgname{Lund University}, \city{Box 118}, \orgaddress{\postcode{221 00} \city{Lund}, \country{Sweden}}}

\affil[3]{\orgdiv{Division of Synchrotron Radiation Research, Department of Physics}, \orgname{Lund University}, \city{Box 118}, \orgaddress{\postcode{221 00} \city{Lund}, \country{Sweden}}}

\affil[4]{\orgdiv{NanoLund}, \orgname{Lund University}, \city{Box 118},  \orgaddress{\postcode{221 00} \city{Lund}, \country{Sweden}}}

\affil[5]{\orgdiv{Wallenberg Initiative Materials Science for Sustainability, Department of Electrical and Information Technology}, \orgname{Lund University}, \city{Box 118}, \orgaddress{\postcode{221 00} \city{Lund}, \country{Sweden}}}

\affil[6]{\orgdiv{LINXS Institute of Advanced Neutron and X-ray Science (LINXS)}, \orgname{Lund University}, \city{Box 118}, \orgaddress{\postcode{221 00} \city{Lund}, \country{Sweden}}}
\abstract{
As hafnia-based ferroelectrics are scaled to thicknesses of only a few nanometers, the chemistry of electrode interfaces becomes important for their electrical properties.
Yet the reactions governing interface formation during the initial stages of atomic layer deposition (ALD) remain poorly understood.
Here, operando ambient-pressure X-ray photoelectron spectroscopy reveals distinct reaction chemistry during Hf$_{0.5}$Zr$_{0.5}$O$_2$ (HZO) growth on \ce{TiN} using structurally analogous tetrakis(dimethylamido) hafnium (TDMAHf) and zirconium (TDMAZr) precursors.
Whereas TDMAHf largely follows conventional self-limiting ALD, TDMAZr exhibits extensive ligand removal and continued oxide growth even before water exposure, potentially sustained by oxygen migration from the native oxide on \ce{TiN}.
Furthermore, TDMAZr reaction products remain detectable after subsequent ALD half-cycles, suggesting unintended incorporation into the oxide.
These differences are accompanied by higher leakage currents and stronger temperature-dependent hysteresis under positive bias in HZO capacitors where deposition was initiated with TDMAZr.
Our findings highlight the importance of starting precursor selection in controlling buried interfaces in ultrathin hafnia-based material stacks.

}

\keywords{Hafnia-based ferroelectrics, Atomic layer deposition, Operando AP-XPS, Electrode interfaces, Surface reaction mechanisms}
\maketitle
\setcounter{secnumdepth}{0}

The solid solution of hafnia and zirconia, Hf$_{0.5}$Zr$_{0.5}$O$_2$ (HZO), has emerged as a leading hafnia-based ferroelectric due to its robust and controllable ferroelectric properties \cite{schroederFundamentalsApplicationsFerroelectric2022,Muller2012-1,parkUnderstandingFormationMetastable2018}, excellent scalability \cite{chernikovaUltrathinHf05Zr052016,parkStudySizeEffect2015,leeUnveilingOriginRobust2021}, and low crystallization temperature compatible with back-end-of-line CMOS processing \cite{lehningerBackEndofLineCompatibleLowTemperature2020,wangImpactMonolayerEngineering2023}.
These properties have motivated the development of HZO-based ferroelectric devices employing ultrathin films, driven by the demand for further device miniaturization, lower operating voltages and improved energy efficiency \cite{borgProspectsAnalogInmemory2025,athleTopElectrodeEngineering2022,toprasertpongLowOperatingVoltage2022}.
As HZO is scaled to thicknesses of only a few nanometres, the interfacial regions represent an increasingly large fraction of the film.
Consequently, the properties of the entire film become increasingly sensitive to the chemistry and structure of these interfaces \cite{hamoudaPhysicalChemistryTiN2020,hsainRoleOxygenSource2022}.
Controlling how these interfaces form is therefore essential for achieving the functional properties of ultrathin HZO films \cite{parkStudySizeEffect2015,siannasMetastableFerroelectricityDriven2022}.

HZO thin films can be grown by atomic layer deposition (ALD) using TDMAZr and TDMAHf as metal-organic precursors, and with \ce{H2O} as the oxidizing agent.
The two precursors are structurally analogous, sharing the same dimethylamido ligands and differing only in their central metal atoms, Hf and Zr, which are chemically related group 4 metals.
Despite their structural similarity, previous studies have demonstrated that the incorporation of a \ce{ZrO2} nucleation layer, and modifications to the initial ALD sequence, can substantially influence the crystallization and ferroelectric properties of HZO films \cite{onayaImprovementFerroelectricityHfxZr1xO22019,songEffectZrO2Seed2023,yuanImpactPreAnnealedZrO22023,liuUltralowvoltageOperationLarge2026}.
However, the underlying surface reaction chemistry during the initial precursor exposure and its role in establishing the electrode/oxide interface remain poorly understood.

X-ray photoelectron spectroscopy (XPS) provides detailed information on the elemental composition and chemical states of surfaces, making it a valuable tool for studying oxide growth \cite{DAcunto2020-1,DAcunto2022-1}.
In this work, time-resolved ambient-pressure X-ray photoelectron spectroscopy (AP-XPS) was used to study the initial stages of HZO ALD on technologically relevant \ce{TiN} electrodes under operando conditions.
The ALD process was performed at the SPECIES beamline at MAX IV using a custom reaction cell to allow AP-XPS measurements during the ALD deposition \cite{Kokkonen2022-1}.
This approach allows changes in substrate chemistry, oxidation states and ligand-related species to be monitored during individual precursor pulses \cite{kokkonenOperandoAmbientPressure2026}, enhancing the information gained from measurements before and after pulse \cite{headAmbientPressureXray2016, dongSituStudyHfO22013}.
This is key, as the reactions of the precursors with the surface occur transiently during precursor exposure, and the formed interface is buried by subsequent cycles.

The results show a significant difference in how TDMAHf and TDMAZr react with the surface native oxide on the TiN substrates, despite their structural similarity. 
These differences in initial growth chemistry are accompanied by differences in the electrical leakage characteristics and response to electrical stress of capacitors with HZO films grown using 50 cycles (approximately 5\,nm).
The work presented herein demonstrates the importance of understanding the reaction dynamics with the underlying substrate.
This work clarifies the importance of precursor order in mixed oxide deposition, laying the foundation for engineering buried interfaces and tailoring the electrical properties of ultrathin HZO films through the choice of deposition sequence.

\subsection{Operando ALD study}
Throughout this work, TZ and TH denote samples for which HZO growth on \ce{TiN} was initiated with TDMAZr and TDMAHf, respectively.
Time-resolved spectra refer to spectra acquired continuously during precursor and water pulsing, whereas high-vacuum (HV) spectra refer to those acquired after evacuation of the reaction cell to high vacuum.

\subsubsection{Initial TDMAZr and TDMAHf deposition}

\begin{figure*}[!htbp]
    \centering
    \includegraphics[width=\textwidth]{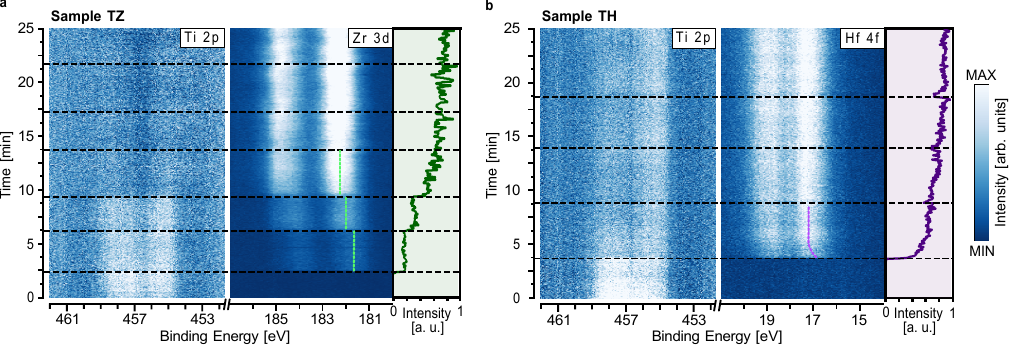}
    \caption{
    \textbf{Time-resolved AP-XPS measurements during the first precursor half-cycle on \ce{TiN}.}
    \textbf{a,b}, Time evolution of the substrate Ti\,2\textit{p} spectra, the precursor metal core-level spectra and their integrated intensities for sample TZ (TDMAZr exposure) (\textbf{a}) and sample TH (TDMAHf exposure) (\textbf{b}).
    Black horizontal lines indicate the timing of the precursor pulses.
    The green and purple dashed lines track the positions of the Zr\,3\textit{d} and Hf\,4\textit{f} intensity maxima, respectively.
    The spectra were acquired at a photon energy of 750\,eV.
    }
    \label{fig:TR_3_TiN}
\end{figure*}

To investigate how the choice of starting precursor influences the initial surface reactions on \ce{TiN}, we start by examining the time-resolved evolution of the Ti\,2\textit{p} and corresponding Zr\,3\textit{d} or Hf\,4\textit{f} core-level spectra during the first precursor deposition (corresponding to an ALD \textit{half-cycle}) (Fig.\,\ref{fig:TR_3_TiN}).

In the case of sample TZ, a signal associated with the deposited metal precursor emerges in the Zr\,3\textit{d} region immediately after the first TDMAZr pulse (Fig.\,\ref{fig:TR_3_TiN}a).
During the second and third pulses, the Zr\,3\textit{d} intensity increases stepwise, accompanied by shifts towards higher binding energies (highlighted by the green dotted line) and stepwise attenuation of the Ti\,2\textit{p} signal.
Subsequent pulses result in only minor intensity increases and no further binding energy shifts, with the main Zr\,3\textit{d} component remaining close to the reported binding energy of 182.5\,eV for \ce{ZrO2} \cite{Chernikova2023-1,azdadValenceBandBehaviour2018}.

In contrast, for sample TH (Fig.\,\ref{fig:TR_3_TiN}b), the Hf\,4\textit{f} intensity increases significantly only with the first TDMAHf pulse, accompanied by attenuation of the Ti\,2\textit{p} signal.
The Hf\,4\textit{f} doublet gradually shifts towards higher binding energies over approximately 1.5\,min, approaching values reported for hafnium oxides \cite{Jones2024-1,Chernikova2023-1,DAcunto2022-1}.
The shifts of the Zr\,3\textit{d} and Hf\,4\textit{f} signals towards higher binding energies indicate that metal-nitrogen bonds to the dimethylamido ligands originally present in the precursor molecules are replaced by metal-oxygen bonds \cite{Timm2018-1}.

\begin{figure}[!htbp]
    \centering
    \includegraphics[width=\columnwidth]{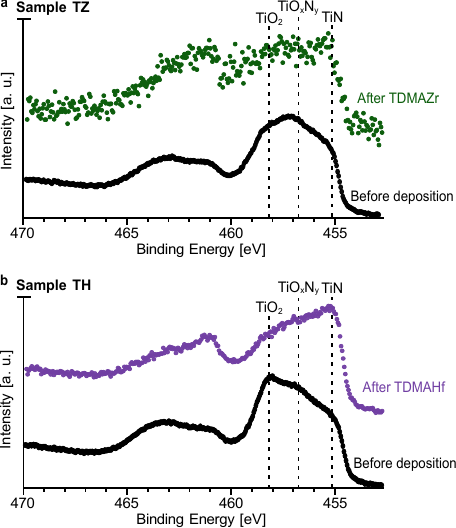}
    \caption{
    \textbf{HV AP-XPS spectra acquired before and after the initial precursor half-cycle on \ce{TiN}.}
    \textbf{a}, Ti\,2\textit{p} spectra for sample TZ (TDMAZr exposure).
    \textbf{b}, Ti\,2\textit{p} spectra for sample TH (TDMAHf exposure).
    Dashed lines mark the binding energy positions of the Ti\,2\textit{p}$_{3/2}$ components of     \ce{TiN}, \ce{TiO_xN_y} and \ce{TiO2}.
    The spectra were acquired at a photon energy of 950\,eV.
    }
    \label{fig:Ti2p_1}
\end{figure}

The high-resolution Ti\,2\textit{p} spectra (Fig.\,\ref{fig:Ti2p_1}) reveal partial removal of the native oxide during precursor deposition, as indicated by the decreasing intensities of the components assigned to TiO$_x$N$_y$ (456.6\,eV) and \ce{TiO2} (458.2\,eV) relative to that assigned to \ce{TiN} (455.1\,eV) \cite{Ti2p_ref1,Ti2p_ref2}.
The time-resolved Ti\,2\textit{p} spectra further indicate that this reduction occurs concurrently with the aforementioned binding energy shifts in the Zr\,r\textit{d} and Hf\,4\textit{f} spectra (Supplementary Fig.\,1, Supplementary Note 1).
The simultaneous formation of Zr or Hf oxide suggests that oxygen removed from the native oxide contributes to the oxidation of the adsorbed precursor during the initial precursor half-cycle.
A similar reduction of oxidized \ce{TiN} during ALD has previously been attributed to oxygen scavenging at the interface \cite{filatovaControlTiNOxidation2018,DAcunto2022-1}.
The reduction or removal of native surface oxides upon precursor exposure has also been observed in other material systems and is commonly referred to as the self-cleaning effect \cite{Timm2018-1,Hinkle2008-1,zhengModelingSituProbing2017,leeReductionNativeOxides2009}.

Interestingly, the substrate Ti\,2\textit{p} signal is substantially more attenuated after TDMAZr deposition than after TDMAHf deposition.
From measurements of this attenuation at different photon energies after deposition, we estimate thicknesses of 28\,\AA{} for the Zr-containing layer on sample TZ and 7.7\,\AA{} for the Hf-containing layer on sample TH, with a relative uncertainty of 15--20\% (Supplementary Note 2).
In conventional ALD, precursor adsorption is limited by the density of available surface hydroxyl groups, resulting in growth of at most one monolayer per cycle.
The estimated thickness of the Hf-containing layer agrees well with that expected for such a process, in which Hf centres form metal-oxygen bonds while retaining a fraction of their original dimethylamido ligands \cite{DAcunto2023-1}.
Further support for this mechanism comes from the O\,1\textit{s} spectra, which reveal a substantial hydroxyl contribution before TDMAHf deposition that is barely detectable after deposition (Supplementary Fig.\,2, Supplementary Note 1).

In contrast, the extended Zr oxide growth during TDMAZr deposition on sample TZ deviates substantially from conventional ALD behaviour.
A possible explanation is that the oxidation of adsorbed TDMAZr species generates additional reactive surface sites, enabling further precursor adsorption and oxide formation without water exposure \cite{DAcunto2022-1}.
The oxygen required for these reactions is likely supplied by the native oxide on \ce{TiN} through migration across the growing Zr oxide layer \cite{bakradzeAtomicTransportMechanisms2011,timmReductionNativeOxides2010}.
Indeed, during TDMAZr deposition, the O\,1\textit{s} intensity remains approximately constant despite progressive attenuation of the substrate Ti\,2\textit{p} signal, indicating continued oxygen incorporation into the growing oxide.
For sample TH, the O\,1\textit{s} intensity instead decreases during the first TDMAHf pulse (Supplementary Fig.\,3, Supplementary Note 1).

The Zr\,3\textit{d} intensity saturates after the third precursor pulse, indicating that the extended oxide growth is ultimately self-limiting, although through a mechanism different from conventional ALD.
If oxygen migration from the underlying oxidized \ce{TiN} sustains the extended growth, oxygen transport towards the growth surface should become increasingly restricted as the oxide thickens.
To examine this hypothesis, the time-resolved evolution of the Zr\,3\textit{d} spectra during the TDMAZr deposition in the third ALD cycle is analysed, following the initial TDMAZr-\ce{H2O}-TDMAHf-\ce{H2O} sequence (Supplementary Fig.\,4a, Supplementary Note 3).
In contrast to the initial TDMAZr deposition, the Zr\,3\textit{d} intensity increases predominantly during the first precursor pulse, similar to that of the inital TDMAHf deposition on sample TH.
This lack of extended oxide growth during the TDMAZr deposition in the third ALD cycle supports the proposed restriction of oxygen migration by the previously deposited oxide, thus limiting the generation of additional reactive surface sites.
This suggests that precursor adsorption at this point is limited by the available surface hydroxyl groups, as in conventional self-limiting ALD.
Indeed, the O\,1\textit{s} spectra reveal a substantial hydroxyl contribution prior to the TDMAZr deposition in the third cycle, which is markedly reduced upon precursor exposure (Supplementary Fig.\,4c, Supplementary Note 3).

\subsection{Precursor reaction chemistry}
\begin{figure*}[]
    \centering
    \includegraphics[width=\textwidth]{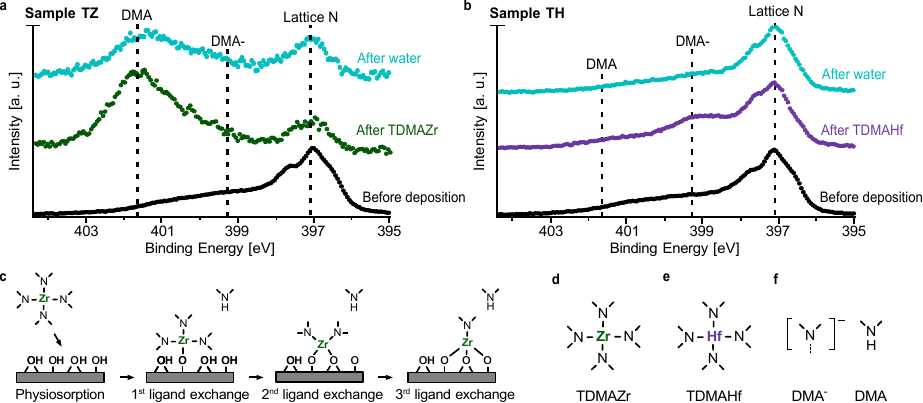}
    \caption{
    \textbf{Evolution of the N\,1\textit{s} spectra and schematic of the conventional ligand-exchange mechanism.}
    \textbf{a,b}, HV N\,1\textit{s} spectra for samples TZ and TH, respectively, acquired before deposition, after the first metal precursor half-cycle and after the first water half-cycle.
    Dashed lines mark the binding energy positions assigned to dimethylamido ligands (DMA$^-$), dimethylamine (DMA) and lattice nitrogen.
    \textbf{c}, Schematic of successive ligand-exchange reactions following physisorption of TDMAZr on a hydroxylated surface.
    \textbf{d-f}, Molecular structures of TDMAZr (\textbf{d}), TDMAHf (\textbf{e}), and DMA$^-$ and DMA (\textbf{f}).
    The spectra were acquired at a photon energy of 750\,eV.
    } 
    \label{fig:N1s_3_TiN}
\end{figure*}

To further investigate the precursor–surface reaction chemistry, the N\,1\textit{s} spectra can be examined, as nitrogen is present in the dimethylamido ligands of both TDMAZr and TDMAHf.
N\,1\textit{s} spectra acquired before deposition, after precursor exposure, and after water exposure of the first ALD cycle for each sample is shown in Fig.\,\ref{fig:N1s_3_TiN}. 
The nitrogen of the N-Ti lattice in the \ce{TiN} substrate can be distinguished by the component at a binding energy of 397.2\,eV.

Following the initial precursor half-cycles on samples TZ and TH, two new N\,1\textit{s} components emerge at approximately 399.2 and 401.6\,eV.
The component at 399.2\,eV is assigned to nitrogen in dimethylamido ligands (DMA$^-$, \ce{N(CH3)2^-}) that remain bonded to the metal centre. Thus, the intensity of the DMA$^-$ component provides a qualitative indication of the amount of dimethylamido ligands remaining on the adsorbed precursor species. The component at 401.6\,eV is attributed to dimethylamine (DMA, \ce{HN(CH3)2}), formed upon protonation and detachment of the dimethylamido ligands from the metal (Hf or Zr) centre \cite{headAmbientPressureXray2016,DAcunto2022-1}.
The molecular structures of the precursors, DMA$^-$, and DMA are shown in Fig.\,\ref{fig:N1s_3_TiN}d-f.

For sample TH, only the DMA$^-$ component can be clearly resolved from the substrate contribution following the initial TDMAHf exposure (Fig.\,\ref{fig:N1s_3_TiN}b) indicating that dimethylamido remains bonded to the Hf metal centres. This, together with the shift of the Hf\,4\textit{f} doublet towards higher binding energies (Fig.\ref{fig:TR_3_TiN}b), suggests partial ligand-exchange during the precursor half-cycle, illustrated in Fig.\,\ref{fig:N1s_3_TiN}c (for TDMAZr).
The disappearance of the DMA$^-$ component upon subsequent water exposure indicates removal of the remaining ligands, in agreement with the conventional ALD reaction mechanism \cite{Timm2018-1}.

In contrast, for sample TZ, the N\,1\textit{s} spectrum following the first TDMAZr half-cycle is dominated by a DMA signal, with only a weak DMA$^-$ contribution (Fig.\,\ref{fig:N1s_3_TiN}a).
The small amount of dimethylamido ligands remaining bonded to the Zr centres of the adsorbed precursor species further suggests that the initial TDMAZr reactions deviate substantially from the conventional ligand-exchange model.
The large DMA contribution is also unexpected, as this is a molecular reaction product that is expected to desorb from the surface.
Interestingly, a substantial fraction of the initial DMA intensity remains after subsequent water exposure (Fig.\,\ref{fig:N1s_3_TiN}a), despite the reaction chamber having been evacuated to high vacuum twice, analogous to the purge steps in conventional ALD.
The DMA component remains detectable even after the TDMAHf and water exposures of the second ALD cycle (Supplementary Fig.\,4b, Supplementary Note 3).
The persistence of DMA throughout subsequent ALD cycles suggests that these molecular reaction products may become incorporated into the growing oxide.

The observed differences in ligand dissociation between TDMAHf and TDMAZr can be compared with the density functional theory calculations of Sriwijaya et al. \cite{sriwijayaChemisorptionTetrakisdimethylamidohafniumHydroxylated2026}, who investigated their respective reactions on hydroxylated \ce{HfO2} and \ce{ZrO2} surfaces.
For both precursors, physisorption is energetically favourable and the first two ligand-exchange steps are exothermic with low activation barriers.
However, at 200\,\textdegree C, the Gibbs free energy change for the third ligand-exchange step is +0.93\,eV for TDMAHf compared with +0.09\,eV for TDMAZr, attributed to the higher bond dissociation energy of Hf-N compared with Zr-N bonds.
Although the calculations considered different oxide surfaces, the hydroxyl groups required for ligand exchange are also present on our substrate (Supplementary Fig.\,2, Supplementary Note 1).
These calculations may therefore explain the limited growth during TDMAHf exposure and the more extensive ligand dissociation observed for TDMAZr.
The extended growth of the Zr oxide during the first half-cycle, however, requires a mechanism beyond sequential ligand exchange and is likely sustained by oxygen migration from the native oxide on \ce{TiN}, as discussed above.

\subsection{Film stoichiometry throughout the experiment}
\begin{figure*}[!htbp]
    \centering
    \includegraphics[width=\textwidth]{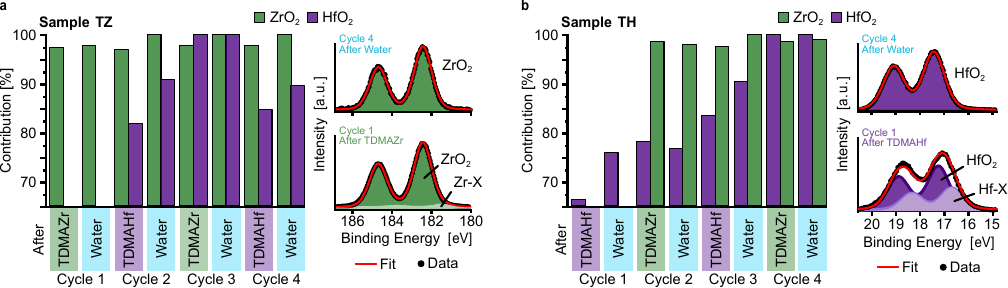}
    \caption{
    \textbf{Evolution of the stoichiometric oxide contributions during the first four ALD cycles.}
    \textbf{a,b}, Contributions of the \ce{ZrO2} and \ce{HfO2} components to the total Zr\,3\textit{d} and Hf\,4\textit{f} intensities for samples TZ and TH, respectively, determined by peak fitting of the HV spectra.
    Representative fitted spectra acquired after the first metal precursor pulse and after the fourth water pulse are also shown.
    The fitted components are shown together with the experimental spectra (black) and the total fits (red).
    The spectra were acquired at a photon energy of 750\,eV.
    }
    \label{fig:OxideConc_3_nature}
\end{figure*}

The differences in ligand-exchange chemistry observed in the N\,1\textit{s} spectra during the first precursor exposure suggest that the extent of metal-oxygen bond formation differs between TDMAZr and TDMAHf.
We now turn to examine how these differences are reflected in the Zr\,3\textit{d} and Hf\,4\textit{f} spectra during the corresponding and subsequent ALD half-cycles.
Fig.\,\ref{fig:OxideConc_3_nature} shows the contribution of the stoichiometric \ce{ZrO2} and \ce{HfO2} components to the total Zr\,3\textit{d} and Hf\,4\textit{f} intensities, respectively, after each ALD step for samples TZ and TH.
The spectra were fitted using two doublets, with one assigned to the stoichiometric oxide based on previously reported binding energies for \ce{ZrO2} \cite{Chernikova2023-1,azdadValenceBandBehaviour2018} and \ce{HfO2} \cite{Jones2024-1,Chernikova2023-1,DAcunto2022-1}.
These additional components, denoted Zr-X and Hf-X, represent contributions from different chemical environments of Zr and Hf, likely including species with remaining dimethylamido ligands after the precursor half-cycles, and hydroxylated species or oxygen-deficient oxides after the water half-cycles.
Details of the peak fitting and component assignments are provided in Supplementary Note 4.1.

The Zr\,3\textit{d} spectra generally contain a large stoichiometric \ce{ZrO2} contribution, indicating that the deposited Zr is predominantly present as fully oxidized \ce{ZrO2}.
In contrast, the Hf\,4\textit{f} spectra show a substantially larger Hf-X contribution, particularly directly following the TDMAHf half-cycles. 
This difference in oxide chemistry closely follows the differences in ligand-exchange observed in the N\,1\textit{s} spectra, with more complete ligand removal and Zr-O bond formation during TDMAZr exposure.
In particular, the formation of predominantly stoichiometric \ce{ZrO2} prior to water exposure provides further evidence that the initial TDMAZr deposition on \ce{TiN} does not follow the conventional ligand-exchange mechanism of ALD.

\subsection{Electrical properties of HZO capacitors}
\begin{figure*}[!htbp]
    \centering
    \includegraphics[width=\textwidth]{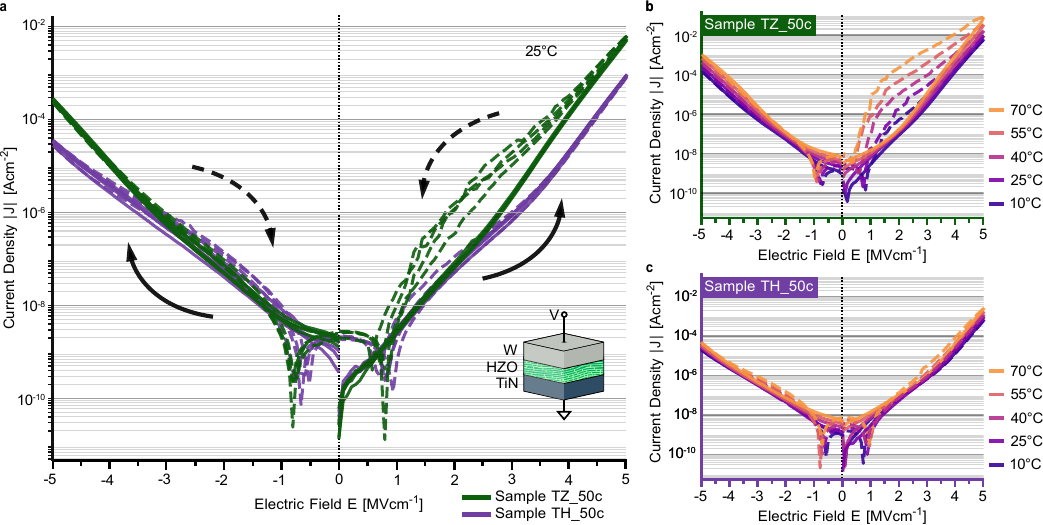}
    \caption{
    \textbf{Electrical characteristics of HZO-based MIM capacitors.}
    \textbf{a}, Absolute current density as a function of electric field ($|J|$-$E$) measured at 25\,\textdegree{}C for five individual devices from each of samples TZ\_50c and TH\_50c, together with a schematic of the MIM stack.
    \textbf{b}, Temperature-dependent $|J|$-$E$ characteristics measured for one device from each sample at 10, 25, 40, 55 and 70\,\textdegree{}C.
    }
    \label{fig:Electrical_3_TiN}
\end{figure*}

To investigate how the observed differences in initial growth chemistry influence the electrical properties, we examine the absolute current density as a function of electric field ($|J|$-$E$) for HZO-based metal-insulator-metal (MIM) capacitors (Fig.\,\ref{fig:Electrical_3_TiN}).
Here, TZ\_50c and TH\_50c denote capacitors with HZO films grown on \ce{TiN} using 50 ALD cycles, starting with TDMAZr and TDMAHf, respectively.
Measurements of five devices per sample at 25\,\textdegree{}C are shown in Fig.\,\ref{fig:Electrical_3_TiN}a, while Fig.\,\ref{fig:Electrical_3_TiN}b and \ref{fig:N1s_3_TiN}c presents measurements of one representative device per sample at temperatures ranging from 10 to 70\,\textdegree{}C.

At low electric fields ($|E|< 2.5$ MV/cm), the two samples exhibit similar current densities, whereas TZ\_50c exhibits higher leakage currents at stronger electric fields.
More notably, TZ\_50c shows pronounced temperature-dependent hysteresis under positive bias, with the current density during the return sweep exceeding that of the outbound sweep.
This behaviour is considerably less pronounced for TH\_50c, revealing a distinct response to electrical stress depending on the starting precursor.
The temperature dependence of the hysteresis was further analysed using an Arrhenius plot, yielding an apparent activation energy of approximately 0.75\,eV across all electric fields where the hysteresis is observed (Supplementary Fig.\,7, Supplementary Note 5).
In our previous study, oxygen-vacancy-related trap states in HZO were identified approximately 0.17 to 0.27\,eV above the Fermi level of the \ce{TiN} electrode \cite{athleTopElectrodeEngineering2022}.
Instead, the apparent activation energy of 0.75\,eV is comparable to reported oxygen-vacancy migration barriers in hafnia-based oxides, making a vacancy-migration-controlled contribution to the measured current plausible \cite{hurFirstPrinciplesStudy2020,sklenardOxygenVacancyHydrogen2023,capronMigrationOxygenVacancy2007}. 
Importantly, under positive bias on the W electrode, these vacancies would be driven towards the \ce{TiN}-side interface, where the native oxide on the \ce{TiN} forms part of the electron-injection barrier.
A redistribution of charged defects near this interface could modify the local electronic structure and electron injection conditions, potentially explaining the higher return-sweep current density and its temperature dependence.

The differences in leakage current and hysteresis may be related to the distinct initial growth chemistry revealed by operando AP-XPS.
The extended oxide growth and possible incorporation of DMA species during the initial TDMAZr deposition suggest a less controlled formation of the \ce{TiN}/HZO interface compared with TDMAHf.
Such deviations from conventional ALD growth may promote the formation of electrically active defects at the interface, potentially contributing to the higher leakage currents and stronger hysteresis observed for TZ\_50c.

\section{Conclusion}

Our results demonstrate that structurally analogous ALD precursors can exhibit qualitatively different surface reaction chemistry during the formation of the metal/oxide interface, in this case \ce{TiN}/HZO.
Operando AP-XPS reveals partial removal of the native oxide on \ce{TiN} during precursor exposure, suggesting oxygen transfer from the substrate to the growing oxide.
During the first ALD half-cycle, TDMAZr exposure results in extended Zr oxide growth with thickness of 28\,\AA{}, compared with 7.7\,\AA{} for the Hf-containing layer formed by TDMAHf exposure.
While the limited growth and sequential ligand removal observed for TDMAHf follow the behaviour expected from the conventional ligand-exchange model of ALD, the extensive ligand removal and continued formation of predominantly stoichiometric \ce{ZrO2} prior to water exposure deviate from this model.
We propose that oxygen migration from the native oxide on \ce{TiN} enables the generation of additional reactive surface sites, sustaining the extended Zr oxide growth.
Furthermore, the persistence of DMA species during subsequent ALD cycles suggests that reaction products formed during the initial TDMAZr exposure may become incorporated into the growing oxide.

These differences in initial growth chemistry are accompanied by distinct electrical behaviour in HZO MIM capacitors with 50 cycles of HZO.
Compared with Hf-first devices, Zr-first capacitors exhibit higher leakage currents at elevated electric fields and more pronounced temperature-dependent and asymmetric hysteresis.
The extended oxide growth and possible incorporation of DMA species may lead to less controlled interface formation and promote the formation of electrically active defects at the TiN/HZO interface.
The hysteresis may involve electric-field-driven redistribution of charged mobile defects, such as oxygen vacancies, thereby modifying electron injection.

Together, these findings highlight the limitations of conventional ALD growth models in describing the initial reactions at material interfaces and identify the choice of starting precursor as an important processing variable for controlling buried interfaces.
This becomes increasingly important as functional hafnia-based oxide films are scaled to thicknesses of only a few nanometres, where interfacial chemistry can strongly influence the overall material properties and device performance.

\section{Methods}
\subsection{Sample preparation}
To prepare samples for operando ALD experiments, a 14\,nm-thick \ce{TiN} film was first deposited at 250\textdegree C in a Cambridge Nanotech Fiji ALD system onto Si(100) substrates by plasma-enhanced ALD using tetrakis (dimethylamido) titanium (TDMAT) as the Ti precursor and an \ce{Ar}/\ce{N2} plasma to supply nitrogen.
TDMAT was pulsed for 0.8\,s followed by a 5\,s purge, and subsequent \ce{Ar}/\ce{N2} plasma for 40\,s at a power of 300\,W using a gas mixture of 450\,sccm Ar and 50\,sccm \ce{N2}. This was also followed by a 5\,s purge before the next cycle.
Prior to the AP-XPS experiments, the \ce{Si/TiN} samples were cleaned in a 1:30 buffered oxide etch (BOE) solution for 7\,s, to maintain the same level of native surface oxidation between samples.

\subsection{Operando AP-XPS during ALD}
The AP-XPS experiments were performed at the AP-XPS endstation of the SPECIES beamline at MAX IV Laboratory, Lund, Sweden, equipped with an ambient-pressure reaction cell in which ALD is performed while allowing for x-ray access \cite{Kokkonen2022-1}.
The sample temperature was maintained at 200\textdegree C  and the TDMAZr and TDMAHf precursor bottles were maintained at 80\textdegree C throughout all depositions.
Ti\,2\textit{p}, N\,1\textit{s}, C\,1\textit{s}, O\,1\textit{s}, Zr\,3\textit{d}, and Hf\,4\textit{f} core-level spectra were continuously acquired during precursor and water pulses using a photon energy of 750\,eV at an acquisition rate of approximately 0.3\,Hz.
After each TDMAHf, TDMAZr, or water pulse, the reaction cell was pumped to HV, allowing HV-spectra to be acquired at photon energies between 70 and 950\,eV.
Two AP-XPS experiments were performed on \ce{TiN}, using either TDMAZr or TDMAHf as the starting precursor in the ALD process. 
In each experiment, four ALD cycles were performed, where each cycle consisted of a metal-organic precursor deposition  followed by deposition of water. 
The type of metal-organic (TDMAZr or TDMAHf) was interchanged between each cycle.
In each half-cycle step, metal-organic precursor or water, the precursor was pulsed several times to promote full surface saturation at each step. 

\subsection{XPS peak fitting} \label{sec:Method/XPS peak fitting}
The core-level spectra were fitted and analysed using Python together with the \texttt{lmfit} package \cite{newvilleLMFITNonLinearLeastSquares2025}.
The ZrO$_2$ and HfO$_2$ components were identified by the main Zr\,3\textit{d}$_{5/2}$ and Hf\,4\textit{f}$_{7/2}$ peaks at approximately 182.8 and 17.5\,eV, respectively, in agreement with reported values for stoichiometric \ce{ZrO2} \cite{Chernikova2023-1,azdadValenceBandBehaviour2018} and \ce{HfO2} \cite{Jones2024-1,Chernikova2023-1,DAcunto2022-1}.
Lower binding energy components needed to acquire a good fit, 1.1\,eV and 0.55\,eV below the ZrO$_2$ and HfO$_2$ components, respectively, represent unresolved intermediate chemical states in the ALD process. 
Parameters used to fit the core level spectra can be found in Supplementary Table 2 of Supplementary Note 4. 
In the Ti\,2\textit{p} spectrum, the \ce{TiN}, TiO$_x$N$_y$, and \ce{TiO2} components were identified by their main Ti\,2\textit{p}$_{3/2}$ peak at around 455.1, 456.6, and 458.2\,eV respectively \cite{Ti2p_ref1,Ti2p_ref2}. 
The components at around 399.2 and 400.7\,eV in the N\,1\textit{s} spectrum were attributed to the DMA$^-$ and DMA, in agreement with previous studies on ALD using TDMA-precursors \cite{headAmbientPressureXray2016,DAcunto2022-1}. 

\subsection{Fabrication and characterization of MIM capacitors}
Samples for electrical measurements were fabricated using an ALD system (Picosun Sunale R-100), in which 50 cycles of HZO (approximately 5\,nm) were deposited on \ce{TiN}  at 200\,\textdegree C using TDMAHf, TDMAZr, and water. 
The \ce{Si/TiN} substrates were prepared in the exact same manner as for the AP-XPS experiments, to facilitate comparison. Consistent with the AP-XPS experiments, two samples were prepared by varying the starting precursor (TDMAZr or TDMAHf).
Top electrodes were defined by first depositing a 50\,nm-thick W film was deposited onto the HZO by DC sputtering at 100\,W using an Ar carrier gas flow of 9\,sccm.
Subsequently, a 5\,nm Ti adhesion layer and a 200\,nm Au layer were deposited by electron-beam evaporation and patterned using UV lithography followed by lift-off.
The patterned Au layer was then used as an etch mask for dry etching the W layer using \ce{SF6}, thereby defining circular metal-insulator-metal (MIM) capacitor structures with a radius of 25\,$\mu$m.
Electrical characterization was performed using an MPI TS2000-SE probe station equipped with a Keysight B1500A parameter analyser.
Current density-voltage (J-V) measurements were carried out at different temperatures to evaluate the leakage characteristics of the HZO films.

\backmatter

\bmhead{Supplementary information} Supplementary material associated with this article can be found, in the online version \textit{DOI}.

\bmhead{Funding}
This work was partly supported by Vetenskapsrådet (Swedish Research Council, VR) grants (2023-04583, 2021-05627, and 2025-04599) and by the Wallenberg Initiative Materials Science for
Sustainability (WISE) funded by the Knut and Alice Wallenberg Foundation. 
We also acknowledge financial support by NanoLund.

\bmhead{Competing interests}
Not applicable.

\bmhead{Ethics approval and consent to participate}
Not applicable.

 \bmhead{Acknowledgement}
We acknowledge the MAX IV Laboratory for beamtime on the Species beamline under proposal 20240620. Research conducted at MAX IV, a Swedish national user facility, is supported by Vetenskapsrådet (Swedish Research Council, VR) under contract 2023-04583, Vinnova (Swedish Governmental Agency for Innovation Systems) under contract 2018-04969 and Formas under contract 2019-02496. This work was partially supported by the Wallenberg Initiative Materials Science for Sustainability (WISE) funded by the Knut and Alice Wallenberg Foundation.
We thank Esko Kokkonen of the SPECIES beamline staff for their support during the operando AP-XPS experiments at MAX IV Laboratory. 
Finally, we also thank Martina Müller for discussions on the interpretation of the AP-XPS results. 

\bmhead{Consent for publication}
Not applicable.

\bmhead{Data Availability}
All experimental data that support the findings of this study are present in the Article and its Supplementary Information. All raw data generated during the current study are available from the corresponding authors upon request.

\bmhead{Materials Availability}
The materials and samples generated in this study are available from the corresponding author upon reasonable request.

\bmhead{Code Availability}
The code used to analyse the AP-XPS data is publicly available at \href{https://github.com/ErikWikareLU/ELUXPS}{GitHub}. 
The code used in the Article for analysis of the electrical data are available from the corresponding author upon request. 

\bmhead{Author Contribution}
E.W. and M.B. conceived and designed the study and supervised the project.
E.W. prepared the samples, fabricated the capacitors and performed the electrical measurements.
All authors participated in the operando AP-XPS experiments at MAX IV Laboratory.
E.W. analysed the XPS data with contributions from R.J., J.K., and R.T. and interpreted the electrical measurements with contributions from A.A.
E.W. wrote the manuscript with input from all authors.
All authors discussed the results and contributed to the revision of the manuscript.



\section*{Supplementary material}

# Supplementary Note 1 Self-cleaning of the TiN native oxide

Fig. 1 shows the evolution of the substrate TiN, native oxide ($TiO_2$ and $TiO_xN_y$), and deposited metal (Zr or Hf) signal intensities during the initial precursor deposition on TiN substrates. The combined $TiO_2$ and $TiO_xN_y$ intensity was extracted from the time-resolved Ti 2*p* data over a binding energy range of 456.8 to 459 eV. The TiN intensity was extracted from the corresponding binding energy range of 454.5 to 456 eV. The Zr and Hf intensities were extracted from the time-resolved Zr 3*d* and Hf 4*f* data, respectively, using binding energy ranges covering the entire spin-orbit doublets. The Zr and Hf signal intensities were scaled by arbitrary factors to allow them to be plotted together with the TiN signals.

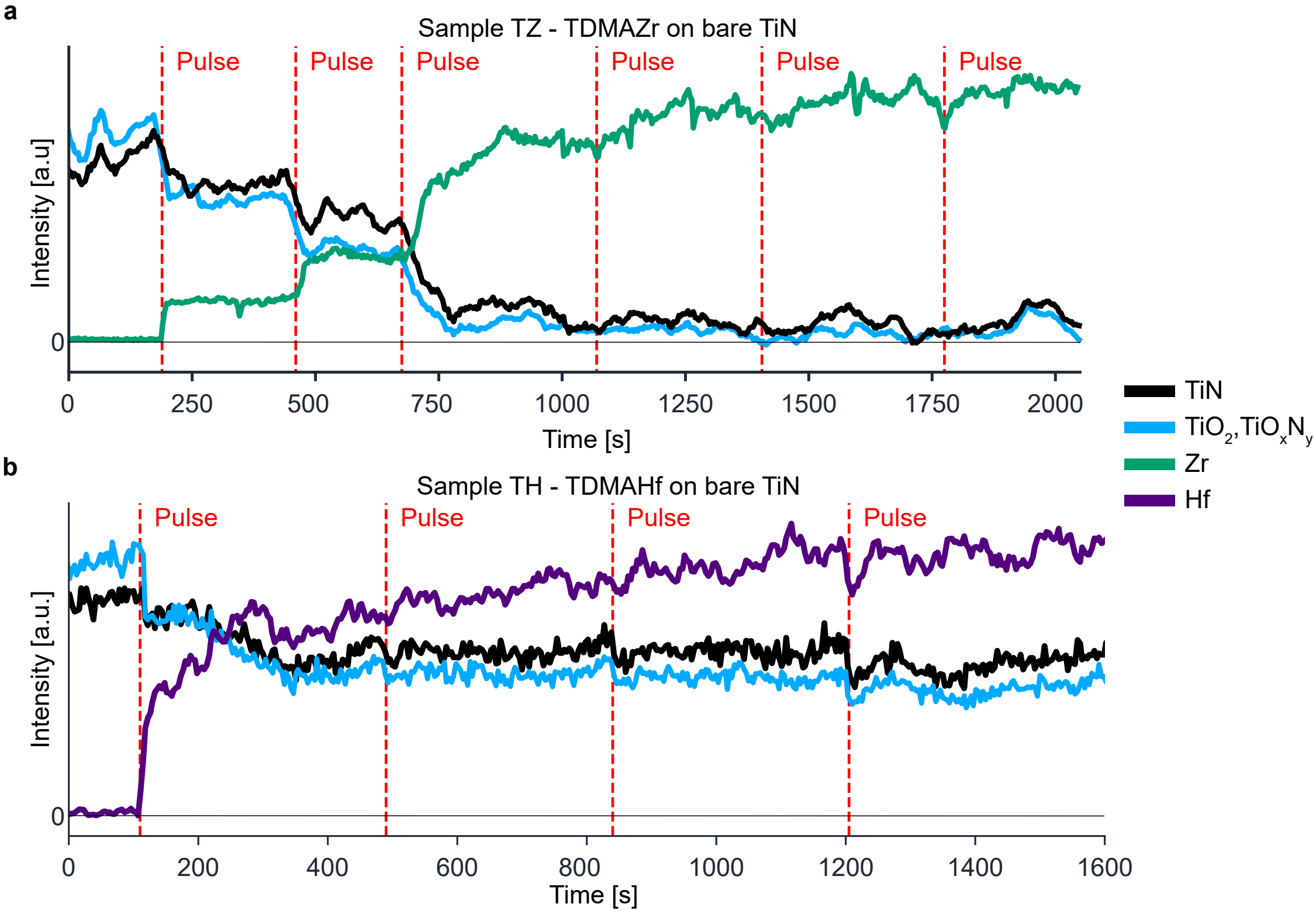


**Supplementary Fig. 1: Time-resolved core-level intensities during the initial precursor half-cycle on native-oxide-covered TiN.** **a**, Extracted intensities of the TiN, $TiO_xN_y$ + $TiO_2$, and Zr 3*d* signals during TDMAZr deposition on sample TZ. **b**, Corresponding TiN, $TiO_xN_y$ + $TiO_2$, and Hf 4*f* intensities during TDMAHf deposition on sample TH. Red dashed lines indicate the timing of the precursor pulses.

For both samples, the first precursor pulse results in a decrease in the TiN-oxide-related signal intensity relative to the TiN component. For sample TZ, the relative intensity of the oxide components decreases further after the second pulse. After the third pulse, the substrate signals are almost completely attenuated, making it difficult to determine the relative intensities of TiN and its native oxides with sufficient certainty. In contrast, for sample TH, the relative intensities of the TiN to the TiN-oxide component remain approximately unchanged after the second and subsequent pulses.

Despite the substantial difference in the thickness of the deposited layers following the initial TDMAZr and TDMAHf exposures, the HV Ti 2*p* spectra presented in Fig. 2 of the main text reveal substantial contributions from both $TiO_xN_y$ and $TiO_2$ after the respective precursor half-cycles, with qualitatively similar relative fractions. The limited growth during

TDMAHf exposure can therefore not be attributed to complete depletion of the native oxide on TiN. Although differences in oxygen transport through the deposited layers cannot be excluded, these observations suggest that the contrasting growth behaviour originates from differences in the surface reaction chemistry of the two precursors.

## Supplementary Note 1.1 O 1*s* evolution

Supplementary Fig. 2 shows the O 1*s* spectra acquired for both samples before and after precursor deposition. The component centred at approximately 530.5 eV is attributed to lattice oxygen in the native oxide on TiN, whereas the component at approximately 531.4 eV is assigned to surface hydroxyl groups [3]. The comparable relative intensities of the hydroxyl components indicate similar degrees of surface hydroxylation for the two samples prior to precursor exposure.

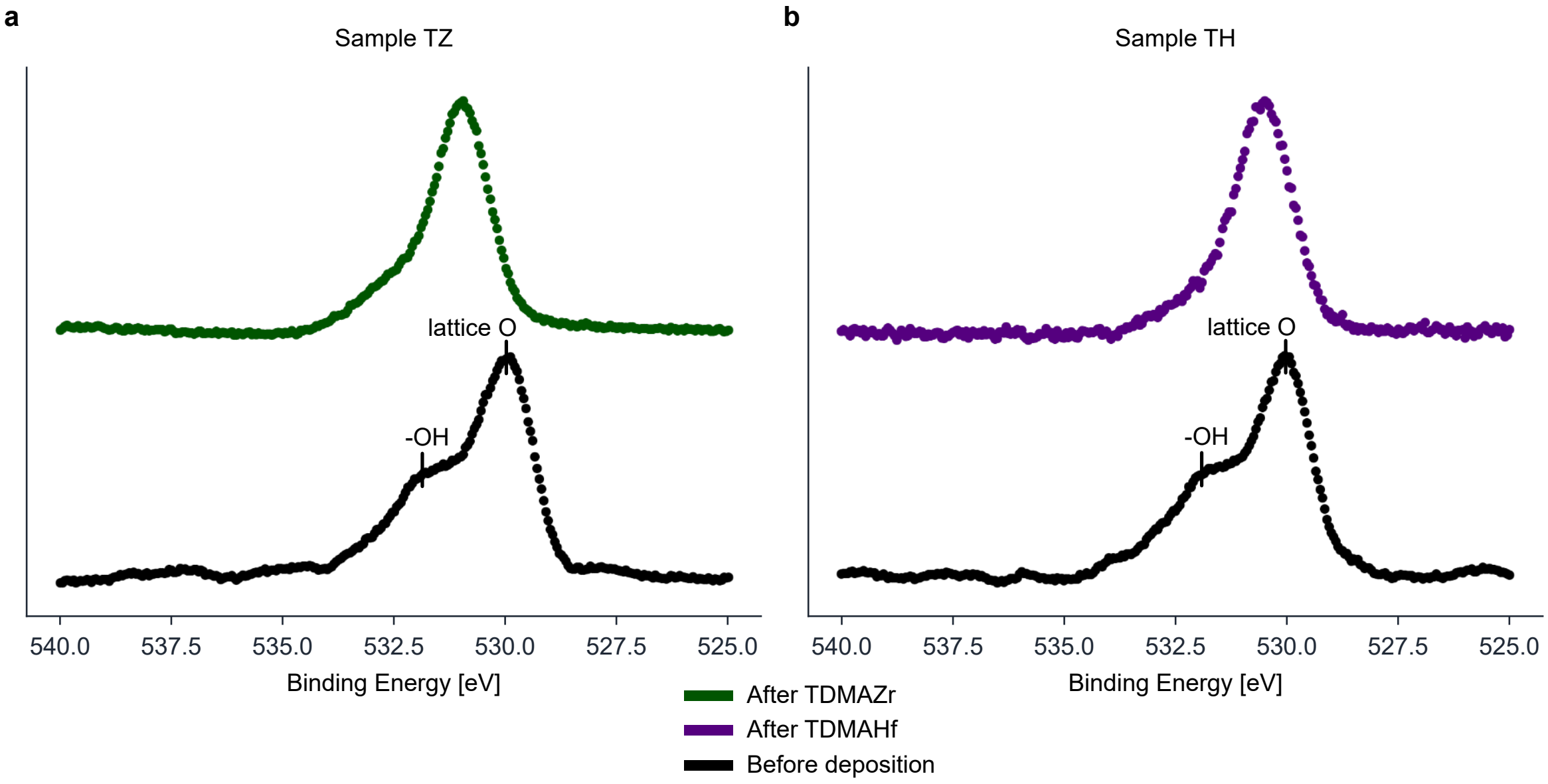


**Supplementary Fig. 2: O 1*s* spectra before and after the initial precursor half-cycle on TiN.** Spectra for samples TZ and TH acquired before and after exposure to TDMAZr and TDMAHf, respectively. The spectra were acquired at a photon energy of 650 eV.

Supplementary Fig. 3 shows the time-resolved evolution of the O 1*s* spectra during the initial TDMAZr and TDMAHf depositions on samples TZ and TH, respectively, together with the integrated spectral intensities between 528 and 533 eV. For sample TZ, the O 1*s* intensity remains approximately constant throughout TDMAZr deposition, despite substantial attenuation of the substrate oxide components in the Ti 2*p* spectra (Fig. 1 of the main text). This suggests that the attenuation of the O 1*s* signal originating from the underlying native oxide is compensated by oxygen incorporated into the growing Zr oxide layer. In contrast, the O 1*s* intensity decreases during the first TDMAHf pulse and remains approximately constant during subsequent pulses, with no evidence of continued oxygen incorporation.

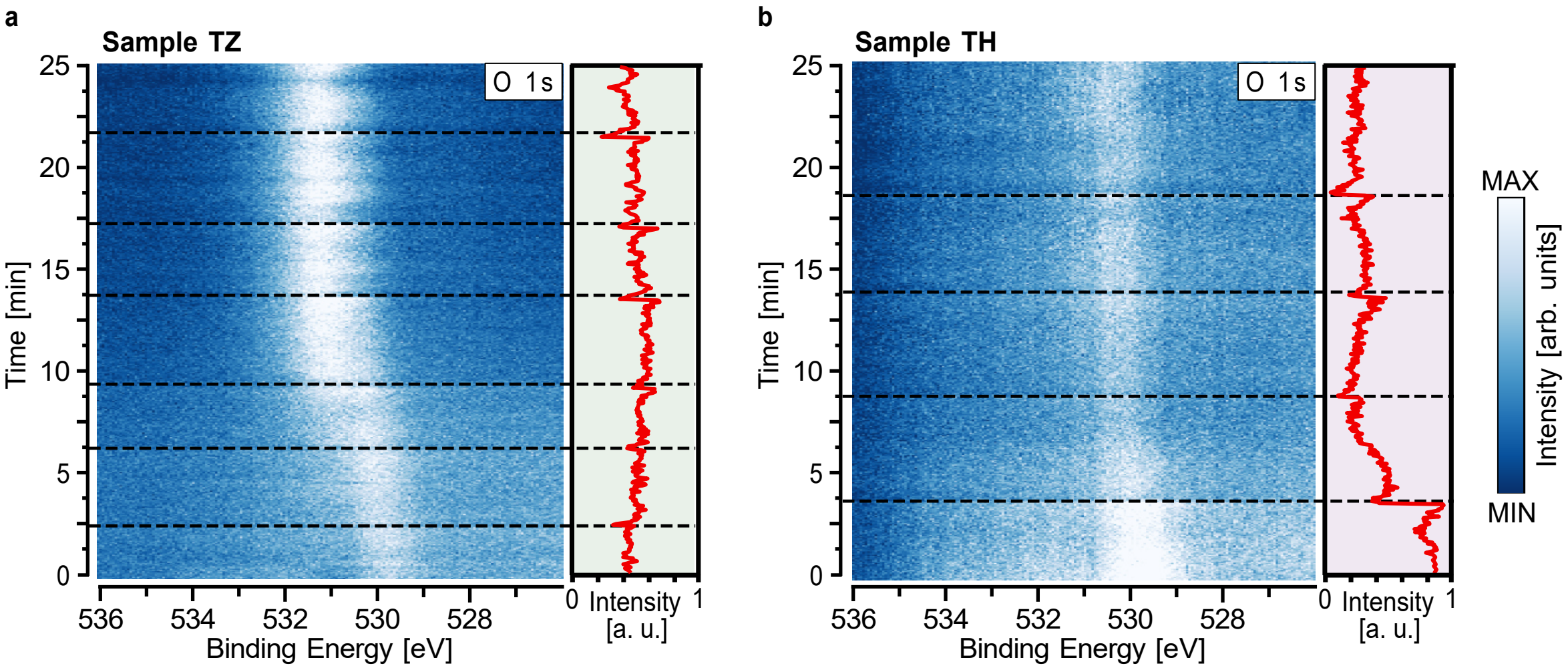


**Supplementary Fig. 3: Time-resolved evolution of the O 1*s* spectra during the first precursor half-cycle. a,b**, O 1*s* spectra and integrated spectral intensities between 528 and 533 eV for samples TZ and TH, respectively. Black horizontal lines indicate the timing of the TDMAZr pulses for sample TZ and the TDMAHf pulses for sample TH. The spectra were acquired at a photon energy of 750 eV.

## Supplementary Note 2 Thickness estimation

The oxide thickness can be estimated from the evolution of the substrate Ti 2*p* core-level signal. The emitted photoelectrons are attenuated by the oxide layer according to

$$I_{Ti\,2p} = I^0_{Ti\,2p} \exp\left(-\frac{d_{\text{oxide}}}{\text{IMFP}^{\text{oxide}}(E_{\text{photoelectron}})}\right) \tag{1}$$

where $I_{Ti\,2p}$ and $I^0_{Ti\,2p}$ are the Ti 2*p* photoelectron intensities after and before deposition, respectively, $d_{\text{oxide}}$ is the oxide thickness, and $\text{IMFP}^{\text{oxide}}$ is the inelastic mean free path (IMFP) of the emitted photoelectrons [9]. The IMFP were estimated using the NIST Electron Effective Attenuation Length (EAL13) database [6]. For a $ZrO_2$ overlayer, the IMFP of the Ti 2*p* photoelectrons were estimated to be approximately 8.50 and 11.75 Å at photon energies of 750 and 950 eV, respectively. For a $HfO_2$ overlayer the corresponding IMFP were estimated to be 7.83 and 10.39 Å, respectively.

Using the intensities measured at different photon energies after the initial precursor deposition on samples TZ and TH, i.e., half-cycle 1, the thicknesses of the Zr- and Hf-containing layers are estimated to be 28.7 and 7.7 Å, respectively. The estimated layer thicknesses are subject to a relative uncertainty of approximately 15-20%, arising primarily from the intrinsic uncertainty in the calculated inelastic mean free paths (IMFPs). Despite this uncertainty, the substantial difference in layer thickness between samples TZ and TH clearly demonstrates the contrasting growth behaviour during the initial precursor half-cycle. Additionally, for sample TH, the N 1*s* spectrum shown in Fig. 3 of the main text show that several DMA ligands remain associated with the adsorbed precursor species. Therefore, a more accurate thickness estimate would require a revised attenuation length, since the calculation assumes a $HfO_2$ overlayer. The measured raw intensities were normalized using the photoionization cross-section of the Ti 2*p* core level and the flux curve of the SPECIES beamline. The calculations also considered different IMFP in $ZrO_2$ and $HfO_2$. The photo-ionzation cross-section and photon flux at 750 eV and 950 eV photon energy and IMFP at the resulting kinetic energy used for the thickness estimation are presented in Supplementary Table 1. Atomic photoion-

ization cross sections were obtained from the Elettra WebCrossSections database, based on the theoretical calculations of Yeh and Lindau [11]. The cross sections were evaluated at the corresponding incident photon energies, using the appropriate atomic subshells.

## Supplementary Note 3 Additional XPS spectra of sample TZ

As discussed in the main text, the extended Zr oxide growth during the initial TDMAZr deposition may be enabled by the generation of additional reactive surface sites through the oxidation of adsorbed TDMAZr species. If the oxygen required for these reactions originates from the native oxide on TiN, the formation of an oxide layer may restrict the supply of oxygen to the growth surface during subsequent ALD cycles. To examine this possibility, we analyse the time-resolved evolution of the Zr 3*d* spectra during the second TDMAZr deposition (Supplementary Fig. 4a). The Zr 3*d* intensity increases predominantly during the first precursor pulse, with little to no further increase upon subsequent pulses. Furthermore, no shift in binding energy is observed. This contrasts with the initial TDMAZr deposition,

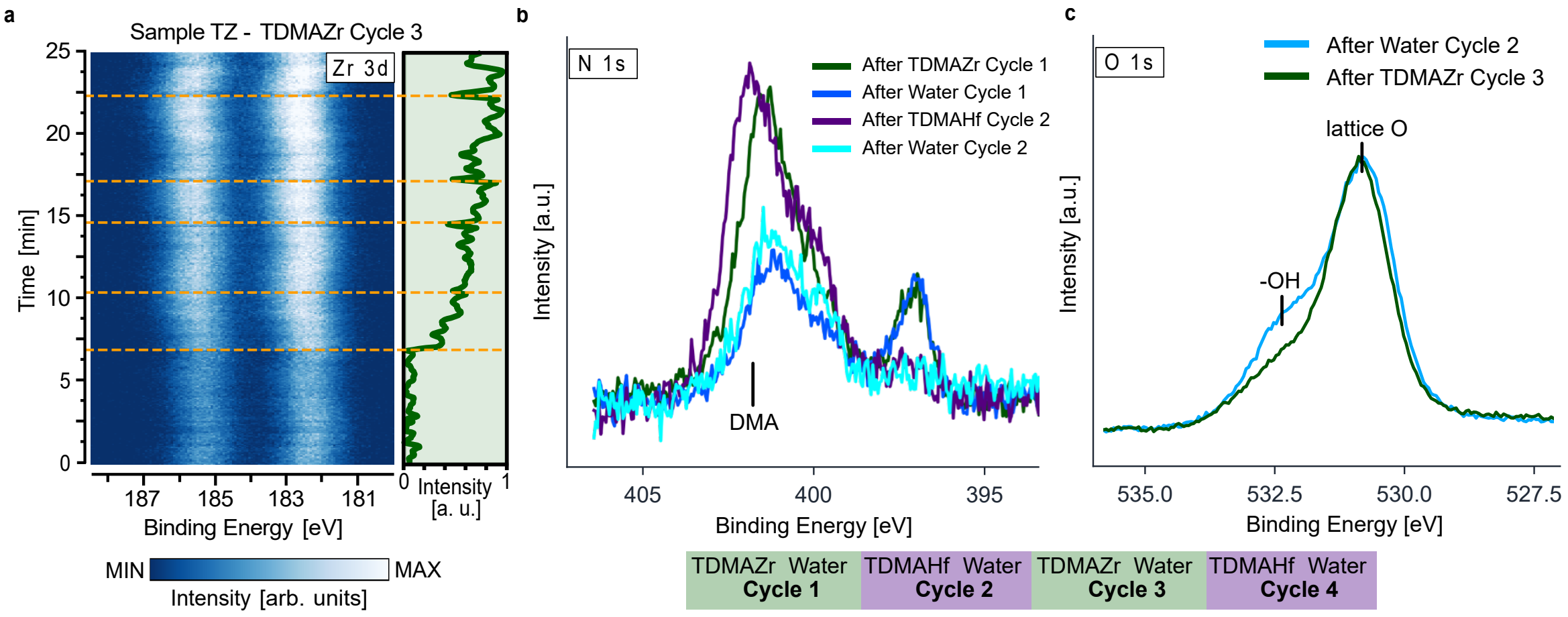


**Supplementary Fig. 4: AP-XPS measurements of sample TZ during the first three ALD cycles.** **a**, Time-resolved Zr 3*d* spectra and their integrated intensities during the second TDMAZr deposition in the third ALD cycle, following the initial TDMAZr-$H_2O$-TDMAHf-$H_2O$ sequence. Yellow horizontal lines indicate the timing of the TDMAZr pulses. **b**, HV N 1*s* spectra acquired after each precursor and water exposure during the first two ALD cycles. **c**, HV O 1*s* spectra acquired after water exposure in cycle 2 and after TDMAZr exposure in cycle 3, normalized to the same maximum intensity. The Zr 3*d* and N 1*s* spectra were acquired at a photon energy of 750 eV and the O 1*s* spectra at 650 eV.

during which the Zr 3*d* intensity continues to increase over three precursor pulses and the doublet shifts towards higher binding energies. The absence of extended oxide growth during the second TDMAZr deposition supports the proposed role of oxygen migration from the underlying oxidized TiN in generating additional reactive surface sites during the initial precursor exposure.

Supplementary Fig. 4b shows the HV N 1*s* spectra acquired after each half-cycle of the initial two ALD cycles. Although the DMA intensity decreases upon water exposure following the initial TDMAZr deposition, a substantial contribution remains. The DMA component remains detectable even after the subsequent TDMAHf and water exposures, suggesting that DMA species formed during the initial TDMAZr deposition may become incorporated into the growing oxide.

Supplementary Fig. 4c shows the HV O 1*s* spectra acquired after water exposure in the

second ALD cycle and after TDMAZr exposure in the third ALD cycle, corresponding to the surface before and after the second TDMAZr deposition. Prior to deposition, the spectrum exhibits a substantial component centred at approximately 531.4 eV, attributed to surface hydroxyl groups as discussed above [3]. Following TDMAZr exposure, the intensity of the hydroxyl component relative to that of the lattice oxygen component at 530.5 eV is markedly reduced, suggesting that surface hydroxyl groups are consumed through ligand-exchange reactions.

## Supplementary Note 4 Peak fitting parameters

The experiment data was analysed using Python together with the `lmfit` package [4]. The parameters used to peak fit the core level spectra are tabulated in Supplementary Table 2. The binding energies were calibrated using the values of 455.1 eV for the TiN component in the Ti $2p$ spectrum. The line-shape of the Gaussian/Lorentzian sum (SGL) with a 30% contribution of the Lorentzian profile was used for the symmetric peak profiles.

### Supplementary Note 4.1 Zr and Hf spectra and fitting

The HV spectra acquired after each metal-organic precursor (TDMAZr or TDMAHf) deposition and each subsequent water are presented for sample TZ in Fig. 5 and for sample TH in Fig. 6. These spectra were used to calculate the $ZrO_2$ and $HfO_2$ contributions presented in Fig. 4 of the main text. Each spectrum includes the fitted curve, background, and individual Hf $4f$ or Zr $3d$ components. For some Hf $4f$ spectra, an additional O $2s$ component was required to obtain a good fit. The spectral intensities have been scaled by arbitrary factors.

As mentioned in the manuscript, the Zr−$X$ and Hf−$X$ components represent unresolved intermediate chemical states that include partially ligand-exchanged precursor species, hydroxylated species and metal atoms in lower oxidation states. According to the ALD principle, the physiosorbed precursor molecule should undergo ligand exchange to replace a DMA ligand to bond to a surface oxygen. After that, the precursor molecule may undergo several ligand exchanges to replace the remaining DMA ligands. The precursor molecule may also physiosorb onto the surface without replacing a DMA ligand and remain intact on the surface. After water deposition, the spectrum may also contain hydroxilated and oxygen deficient Hf atoms. These chemical environments are expected to give rise to components in the Zr $3d$ and Hf $4f$ spectra at lower binding energies than those associated with stoichiometric $ZrO_2$ and $HfO_2$, respectively. To handle this, the second doublet, Zr−$X$ and Hf−$X$ are constrained to a certain distance to the main $ZrO_2$ and $HfO_2$ and to certain FWHM. These constraints are presented in Supplementary Table 1. Thus, changes in the unresolved intermediate state will be reflected by the intensity of this Zr−$X$ or Hf−$X$ component.

As shown in Fig. 6 of the main manuscript, only after several subsequent water and TDMAZr pulses does the Hf suboxide fraction decrease, resulting in stoichiometric $HfO_2$. The apparent increase in Hf stoichiometry during TDMAZr exposure may be attributed to changes in surface hydroxylation and the local Hf-O bonding environment as the Zr-containing layer forms, consistent with previous observations that hydroxylation influences the Hf $4f$ chemical state during ALD [10]. It is noteworthy that in sample TH, a fully stoichiometric $HfO_2$ is formed only first in the fourth ALD cycle.

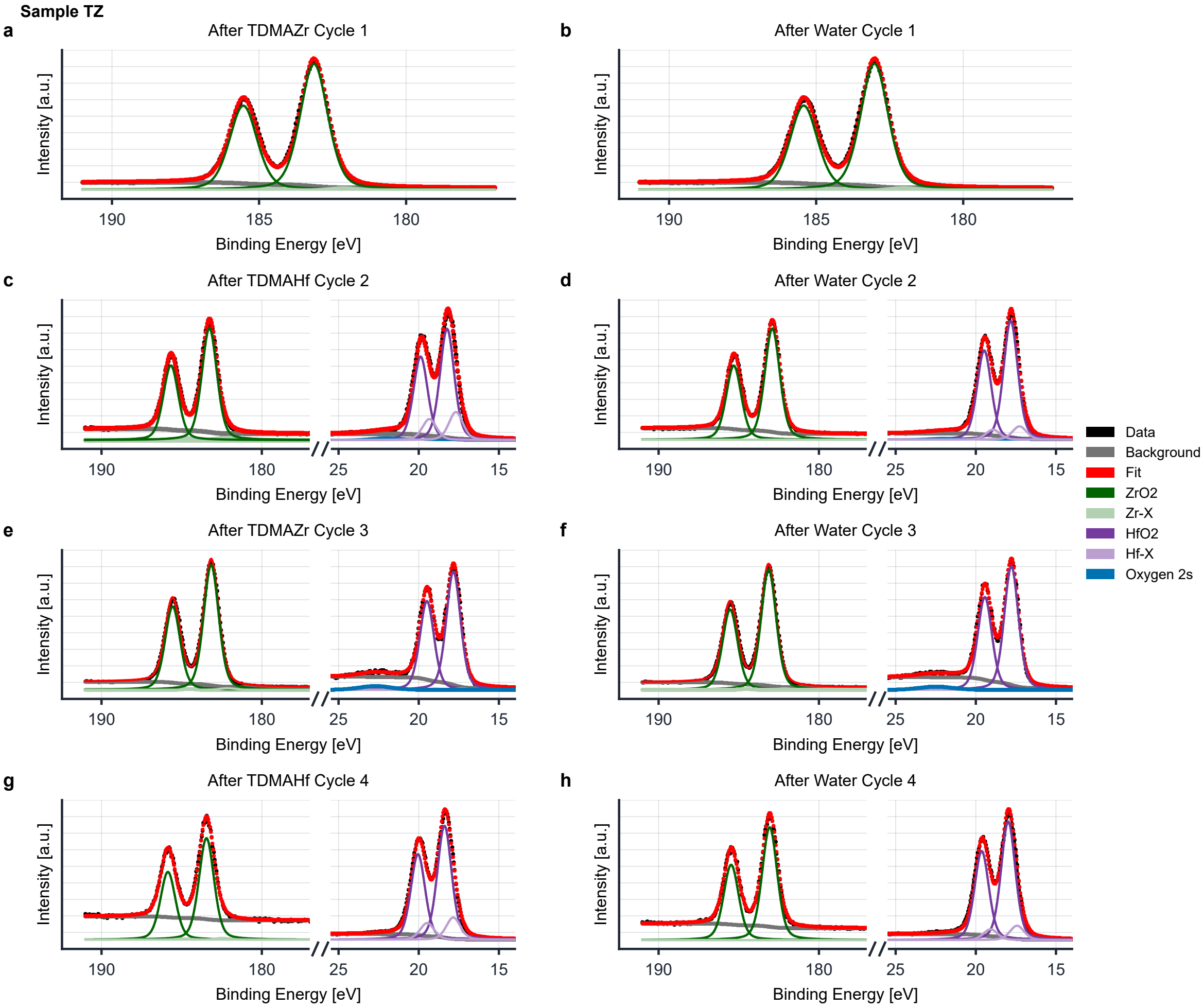


**Supplementary Fig. 5: Peak fitting of the HV Hf 4*f* and Zr 3*d* spectra for sample TZ during the first four ALD cycles.** **a,b**, After TDMAZr and water exposure in cycle 1, respectively. **c,d**, After TDMAHf and water exposure in cycle 2, respectively. **e,f**, After TDMAZr and water exposure in cycle 3, respectively. **g,h**, After TDMAHf and water exposure in cycle 4, respectively. The experimental spectra, total fits, backgrounds and individual components assigned to $ZrO_2$, Zr-X, $HfO_2$ and Hf-X are shown. An additional O 2*s* component is included where required. The spectra were acquired at a photon energy of 750 eV.

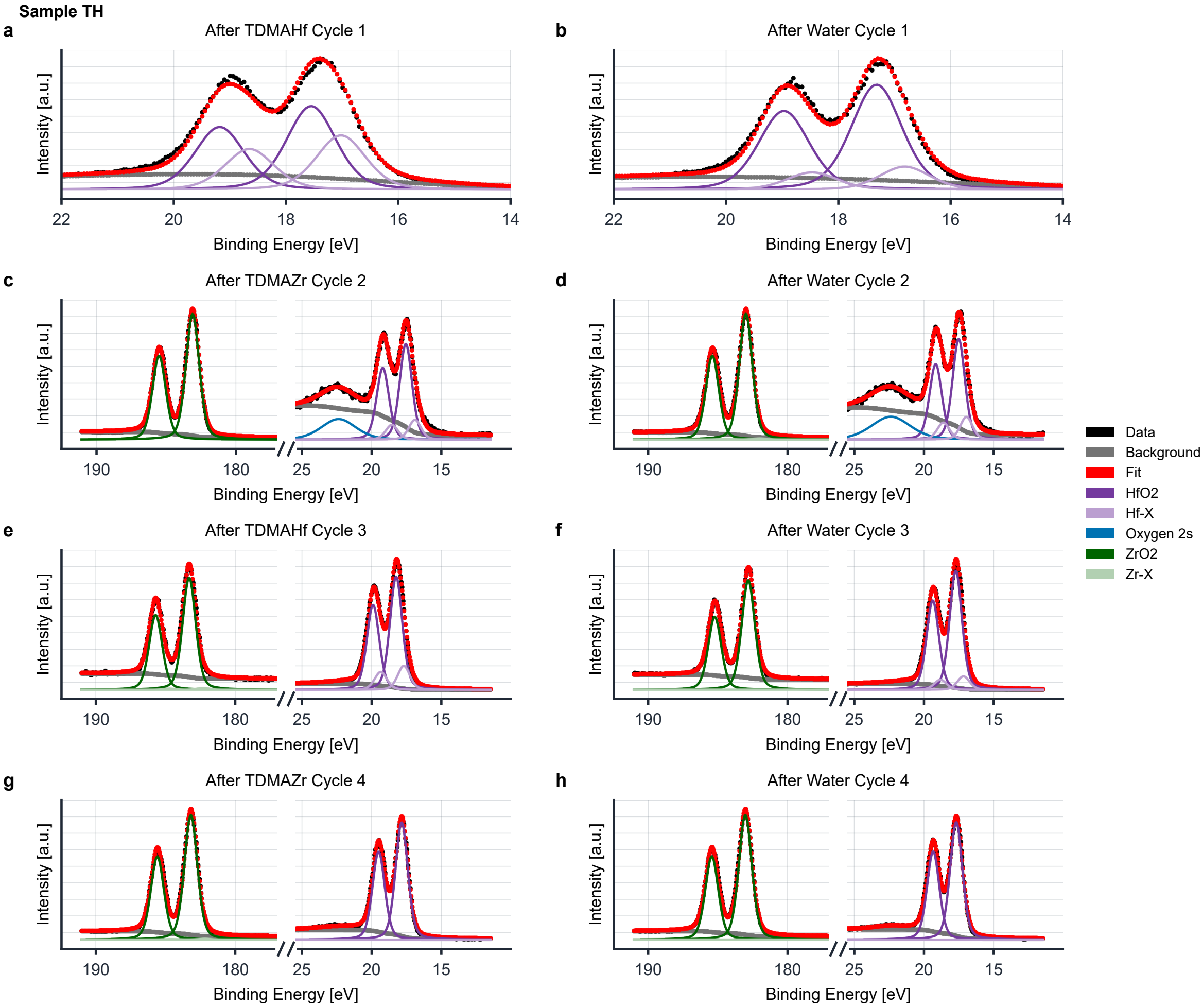



**Supplementary Fig. 6: Peak fitting of the HV Hf 4*f* and Zr 3*d* spectra for sample TH during the first four ALD cycles.** **a,b**, After TDMAHf and water exposure in cycle 1, respectively. **c,d**, After TDMAZr and water exposure in cycle 2, respectively. **e,f**, After TDMAHf and water exposure in cycle 3, respectively. **g,h**, After TDMAZr and water exposure in cycle 4, respectively. The experimental spectra, total fits, backgrounds and individual components assigned to $ZrO_2$, Zr-X, $HfO_2$ and Hf-X are shown. An additional O 2*s* component is included where required. The spectra were acquired at a photon energy of 750 eV.

# Supplementary Note 5 Electrical behavior of sample TZ

As mentioned in the manuscript, the leakage measurements revealed substantial differences between the two samples. At high-electric fields, sample TZ exhibits higher leakage currents and a pronounced hysteresis under positive fields. Fig. 7 illustrates the energy band diagram of a $TiN/TiO_2/HZO/W$ stack at the two extremes of the applied bias ($\pm$ 2.5 V). Although the device stack is not directly comparable to the devices fabricated in the experiment, it can be used to draw qualitative conclusions. The energy band diagrams under applied bias were calculated using the Multi-Dielectric Energy Band Diagram Program developed at Boise State University [8]. The material parameters used for the calculations are summarized in Supplementary Table 3.

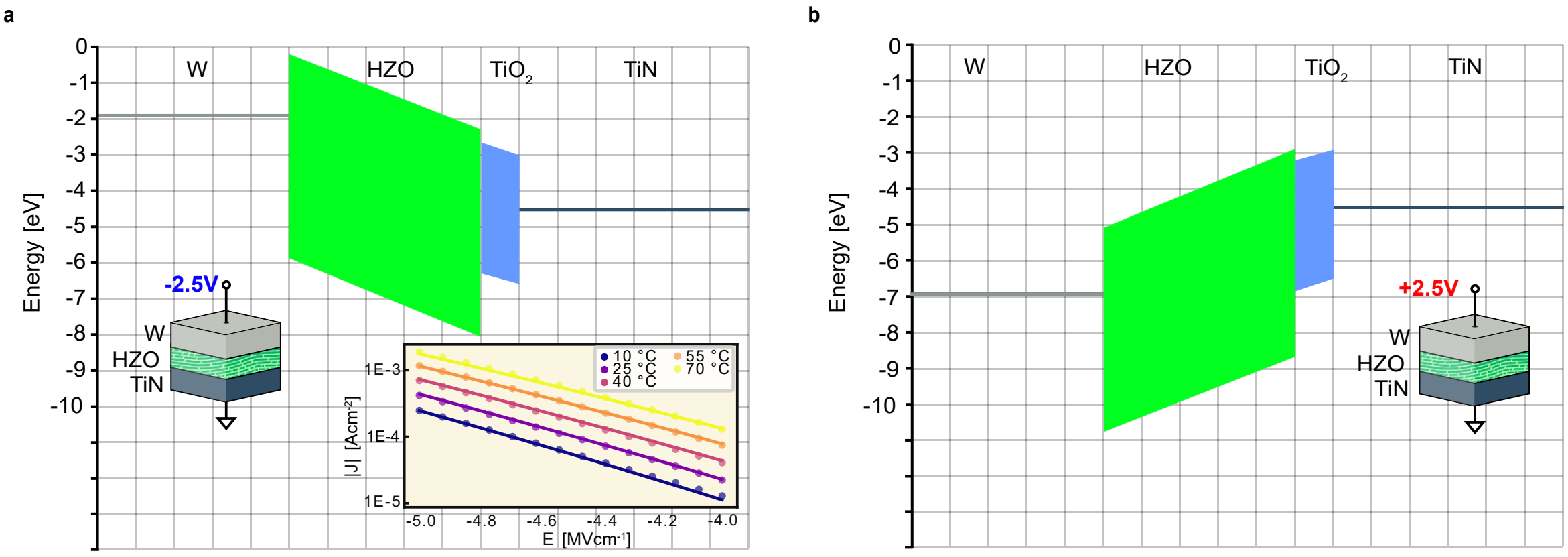



**Supplementary Fig. 7: Energy band diagrams of the $TiN/TiO_2/HZO/W$ device under applied bias.** **a**, Negative bias of $-2.5$ V. **b**, Positive bias of $+2.5$ V.

Under negative bias, electron injection is expected to occur from the W-side of the device. No hysteresis is observed and the experimental current density at high (negative) electric fields ($-5MVcm^{-1} < E < -4MVcm^{-1}$) can be fitted well using the Poole-Frenkel (PF) transport model, expressed as

$$J_{\mathrm{PF}} \propto E \exp\left[-\frac{e_0}{k_{\mathrm{B}}T}\left(\varphi_t - \sqrt{\frac{e_0 E}{\pi\varepsilon_0\varepsilon_{r,\mathrm{opt}}}}\right)\right], \tag{2}$$

where $\varphi_t$ is the trap barrier expressed in voltage units, $e_0$ is the elementary charge, $k_{\mathrm{B}}$ is the Boltzmann constant, $T$ is the temperature, and $\varepsilon_{r,\mathrm{opt}}$ is the optical relative permittivity [1]. The experimental data and corresponding Poole-Frenkel (PF) fit are shown in the inset of Fig. 7b. Simultaneous fitting of the current-density data during the return of the sweep at all temperatures yielded an optical relative permittivity of 5.11, in close agreement with previously reported values [2, 5].

Under positive bias, TZ_5nm exhibits a temperature-dependent separation between the forward- and return-sweep current densities, with the latter exceeding the former. To investigate this hysteresis behavior, Arrhenius plots were constructed for selected positive electric fields, $2\,\mathrm{MV\,cm^{-1}} < E < 4.5\,\mathrm{MV\,cm^{-1}}$ (Fig. 8a). Fig. 8b summarizes the apparent activation energies extracted at all measured electric fields. The activation energy is approximately 0.75 eV across the field range of the hysteresis. Error bars indicate the uncertainty in $E_{\mathrm{a}}$ estimated from the OLS (Ordinary Least Squared) regression fits. The standard error of the fitted slope was calculated as

$$\mathrm{SE}(m) = \sqrt{\frac{\sum_i r_i^2/(n-2)}{\sum_i (x_i - \bar{x})^2}}, \tag{3}$$

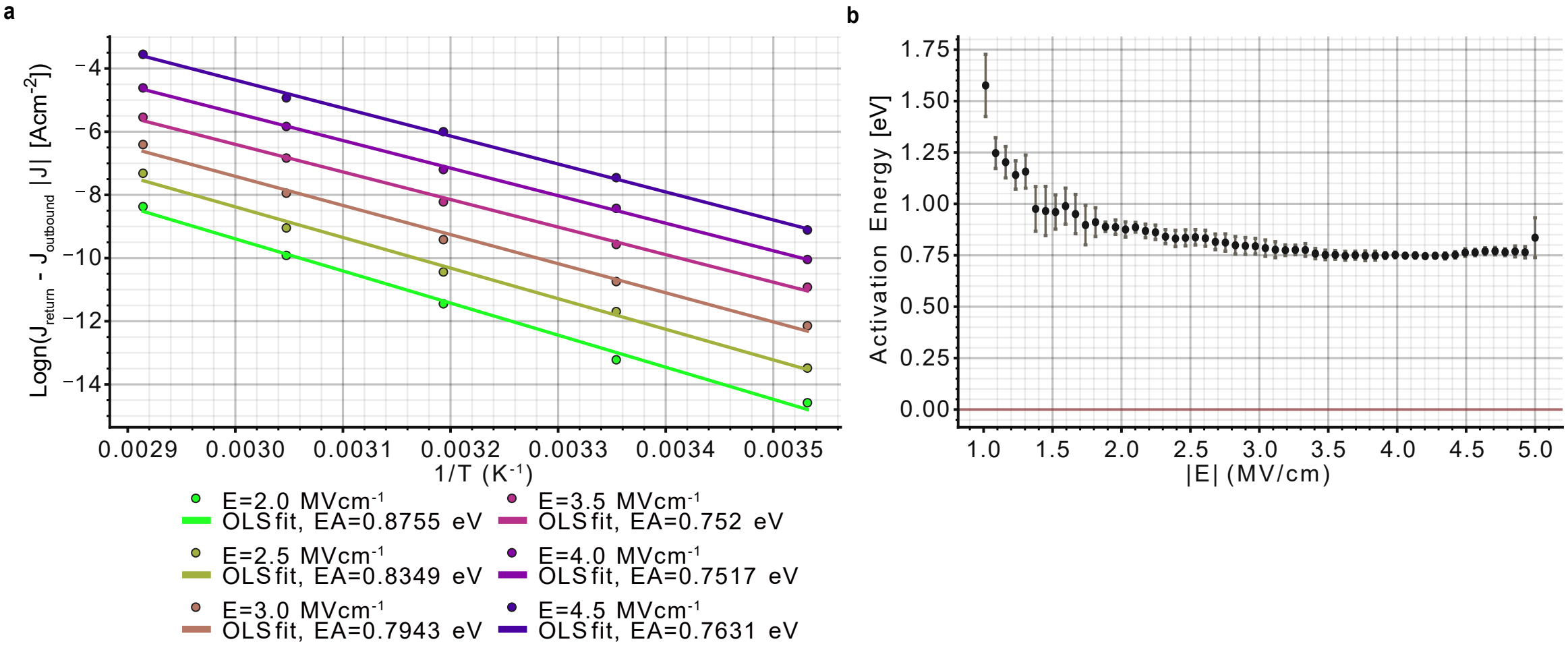


**Supplementary Fig. 8: Arrhenius analysis of the current density hysteresis.** **a**, Arrhenius plots of the hysteresis measured at selected electric fields, together with the corresponding ordinary least-squares (OLS) fits. **b**, Extracted activation energy ($E_{\mathrm{a}}$) as a function of electric field. Error bars represent $\pm 1$ standard error in $E_{\mathrm{a}}$, propagated from the uncertainty in the fitted OLS slope.

where $r_i = y_i - (mx_i + b)$, $n$ is the number of temperature points included in the fit, and $\bar{x}$ is the mean of the $x_i$ values. Error bars show one standard error in $E_{\mathrm{a}}$, calculated as $k_{\mathrm{B}}\mathrm{SE}(m)$; thus, they represent $E_{\mathrm{a}} \pm k_{\mathrm{B}}\mathrm{SE}(m)$.

**Supplementary Table 1** — Parameters used to estimate the film thickness from the attenuation of the substrate Ti $2p$ photoelectron signal.

| Photon energy [eV] | Photon flux [photons $s^{-1}$] | Cross-section [Mb] | Kinetic energy [eV] | $\text{IMFP}_{ZrO_2}$ [Å] | $\text{IMFP}_{HfO_2}$ [Å] |
|---|---|---|---|---|---|
| 750 | $1.66 \times 10^{11}$ | 0.933 | $\sim 295$ | 8.5 | 7.82 |
| 950 | $8.44 \times 10^{10}$ | 0.527 | $\sim 495$ | 11.75 | 10.39 |

**Supplementary Table 2** — XPS fitting parameters

| Core level | | Binding energy[1] [eV] | FWHM[2] [eV] | Spin-orbit splitting [eV] | Area ratio | Lineshape |
|---|---|---|---|---|---|---|
| Zr $3d$ | $ZrO_2$ | 182.8 | 1.104 | 2.39 | 1.5 | SGL(30) |
| | Zr−$X$ | 181.7 | 1.104 | 2.39 | 1.5 | SGL(30) |
| Hf $4f$ | $HfO_2$ | 17.50 | 1.044 | 1.65 | 1.34 | SGL(30) |
| | Hf−$X$ | 16.95 | 1.044 | 1.65 | 1.34 | SGL(30) |
| Ti $2p$ | TiN | 455.1 | - | - | - | - |
| | $TiO_xN_y$ | 456.6 | - | - | - | - |
| | $TiO_2$ | 458.2 | - | - | - | - |
| N $1s$ | DMA | 399.2 | - | NA | NA | - |
| | $DMA^-$ | 400.7 | - | NA | NA | - |

[1] In case of spin-orbit splitting, binding energy of the main peak.
[2] In case of spin-orbit splitting, FWHM of the main peak.

**Supplementary Table 3** — Material Parameters used for the simulation of the energy band structure of a TiN/$TiO_2$/HZO/W capacitor device [1, 7].

| $\text{WF}_{\text{W}}$ [V] | $E_{\text{g}}^{\text{HZO}}$ [eV] | $\epsilon_{\text{HZO}}$ | $\chi_{\text{HZO}}$ [eV] | $d_{\text{HZO}}$ [nm] | $E_{\text{g}}^{TiO_2}$ [eV] | $\epsilon_{TiO_2}$ | $\chi_{TiO_2}$ [eV] | $d_{TiO_2}$ [nm] | $\text{WF}_{\text{TiN}}$ [V] |
|---|---|---|---|---|---|---|---|---|---|
| 4.5 | 5.3 | 25 | 2.4 | 5 | 3.5 | 80 | 2.95 | 2 | 4.3 |

 
\end{document}